\documentclass[prd,aps,preprint,superscriptaddress,floatfix,showkeys,showpacs]{revtex4-2}

\usepackage{graphicx}
\usepackage{amsmath}
\usepackage{xcolor}
\usepackage{amsfonts}
\usepackage{amssymb}

\makeatletter
\def\frontmatter@abstract@produce{%
  \par
  \addvspace{\frontmatter@preabstractspace}%
  \begingroup
   \dimen@\baselineskip
   \setbox\z@\vtop{\unvcopy\absbox}%
   \advance\dimen@-\ht\z@\advance\dimen@-\prevdepth
   \@ifdim{\dimen@>\z@}{\vskip\dimen@}{}%
  \endgroup
  \begingroup
   \prep@absbox
   \unvbox\absbox
   \post@absbox
  \endgroup
  \@ifx{\@empty\mini@notes}{}{\mini@notes\par}%
  \addvspace\frontmatter@postabstractspace
}%
\def\frontmatter@preabstractspace{.15\baselineskip}%
\def\frontmatter@postabstractspace{.15\baselineskip}%
\makeatother

\makeatletter
\@booleanfalse\footinbib@sw
\makeatother

\newcommand{\aligntwo}{&&}

\newcommand{\ep}{\varepsilon}

\newcommand{\bea}{\begin{eqnarray}}
\newcommand{\eea}{\end{eqnarray}}
\newcommand{\be}{\begin{equation}}
\newcommand{\ee}{\end{equation}}

\newcommand{\ts}{\tilde{s}}

\begin{document}

\title{$Q^2$-evolution of parton densities at small $x$
values with the Abelian decomposition of QCD}


\author{L.~P.~Zou}
\affiliation{Sino-French Institute of Nuclear Engineering and Technology, Sun Yat-sen University, Zhuhai 519082, China}

\author{A.~V.~Kotikov}
\affiliation{Bogoliubov Laboratory of Theoretical Physics, Joint Institute for Nuclear Research, 141980 Dubna, Moscow region, Russia}

\author{A.~V.~Lipatov}
\affiliation{Skobeltsyn Institute of Nuclear Physics, Lomonosov Moscow State University, 119991 Moscow, Russia}

\author{P.~Zhang}
\affiliation{School of Physics and Astronomy, Sun Yat-sen University, Zhuhai 519082, China}

\begin{abstract}
We study the $Q^2$-evolution of parton densities at small $x$ in QCD with the Abelian decomposition (the Cho--Duan--Ge decomposition), in which the gauge potential separates into a restricted Abelian part and a gauge-covariant valence part, giving rise to two kinds of gluons: the color-neutral ``nuron'' and the colored ``chromon''.
Solving the Dokshitzer--Gribov--Lipatov--Altarelli--Parisi (DGLAP) evolution equations analytically in the generalized double asymptotic scaling (DAS) approximation, we obtain the Bessel-inspired small-$x$ behavior of the parton densities from a flat initial condition, for both conventional QCD and QCD with the Abelian decomposition.
By diagonalizing the evolution equations exactly, we show that the nuron and chromon densities enter two leading, independently evolving components with coefficients $1/4$ and $3/4$, so that their ratio remains $3:1$ throughout the evolution, independently of the initial conditions, while $f_N+f_C=f_g$ leaves all inclusive observables unchanged; a third component has the Bessel form $J_0(\sigma)$ and vanishes in the $3:1$ case.
Using the combined H1$\&$ZEUS data for $F_2$, we extract the gluon and sea-quark densities in conventional QCD and the nuron and chromon densities in QCD with the Abelian decomposition, obtaining $A_N=A_g/3$ and $A_C=2A_g/3$ with $A_g=1.13\pm0.01$.
\end{abstract}



\maketitle

\section{Introduction} \indent

The theory of Abelian decomposition of QCD \cite{YMCho80,YSSDuan79,YMCho81,YMCho81PRL} assumes the separation of an Abelian component from a
non-Abelian gauge potential, which is referred to
as restricted QCD (RCD). RCD describes the Abelian dynamics of QCD while maintaining the non-Abelian color gauge symmetry. Over nearly 40 years of development, the Abelian decomposition was developed systematically and is now known under two names: the Cho-Duan-Ge decomposition \cite{YMCho80,YSSDuan79,YMCho81,YMCho81PRL}
or the Cho-Faddeev-Niemi decomposition 
\cite{Faddeev:1998eq,Shabanov:1999xy,Gies:2001hk}.
The central object of the decomposition is the restricted potential, which in turn separates into a color-neutral (Maxwellian) part and a topological (Diracian) part; the latter describes the non-Abelian monopole. To the restricted potential one adds a gauge-covariant valence potential, which describes the colored gluons gauge independently. The physical significance of the decomposition is that it identifies the two kinds of gluons that are essential for the dynamics of QCD \cite{YMCho80,YMCho81,YMCho81PRL}: the color-neutral binding gluon (the ``nuron''), described by the restricted potential, and the colored valence gluon (the ``chromon''), described by the valence potential.

One of the reasons underlying the Abelian decomposition is found in the foundations of group theory. Within the framework of group theory, it can be shown
that a color gauge group contains an Abelian subgroup formed using diagonal matrices corresponding to color-neutral gauge potentials. The remaining
off-diagonal matrices carry color information. This separation leads to the existence of two types of gluons: color-neutral and color-bearing. Another reason
is related to QCD confinement and the concept of monopole condensation (see \cite{YMCho81,YMCho81PRL,Nambu:1974zg})
as well as Abelian dominance  \cite{Polyakov:1976fu,tHooft:1981bkw}, which together can be regarded as
possible explanations of the mechanism of confinement. These two approaches have significantly advanced research in the field of Abelian decomposition of QCD.

It is necessary to emphasize the possible explanation of QCD confinement, which is reflected in the theory of Abelian decomposition.
Gluons can be divided into two types: nuron and chromon.  The nuron, which is color-neutral, does not participate in color interactions and, therefore,
is not related to confinement. The chromon carries a color charge and is itself an object of confinement, so that it cannot be the agent that confines; only the
monopole, as the topological part of the gauge potential, can serve as the ``source'' of confinement.
Thus, the study of the dynamics of these gauge potentials and the topological structure is one of the possible directions of the study of confinement.

As already noted, the Abelian decomposition scheme includes the decomposition of a non-Abelian gauge potential into two components: a restricted Abelian part,
which preserves full non-Abelian gauge symmetry, and a gauge-covariant valence part, which describes colored gluons.
It has deep impact in hadron spectroscopy, replacing the quark and gluon model by the  quark and chromon model \cite{Cho:2015rsa}.
Full formal expressions for the decomposition,
as well as the corresponding physical conclusions, can be found in a recent paper \cite{YMChopZLZ}.

An experimental demonstration of the existence of two types of gluons would be important. However, experimental searches for signatures of these two types of gluons have not yet been carried out. In recent papers  \cite{YMChopZLZ,YMCho2019},
it was proposed to analyze the existence of two types of gluons from the point of view of gluon jets.
Since two of the eight gluons are nurons, about one quarter of a gluon jet should be made of nurons and three quarters of chromons; the nuron jet is expected to have a sharper radius and a smaller charged-particle multiplicity than the chromon jet.

Experimentally distinguishing between the two types of gluons is challenging. Fortunately, the connection between QCD theory and experiment is provided by the parton evolution equations. The theoretical interpretation of high-energy collision experiments requires knowledge of parton distribution functions (PDFs) at different scales. These distributions are obtained by solving the QCD evolution equations.

The classical equations of QCD evolution are the Dokshitzer-Gribov-Lipatov-Altarelli-Parisi (DGLAP) equations \cite{DGLAP}, which describe
the $Q^2$ dependence of the parton distributions and which provide accurate predictions for experiments in high-energy physics. The Abelian decomposition yields two types of
gluons involved in $Q^2$-evolution. Thus, in a recent paper\cite{Yang:2024hsj}, the authors examined
the equations of evolution of nurons and chromons in QCD, where it was reasonably assumed
that the total contributions to the evolution equations of the
two types of gluons should correspond to the complete non-Abelian gluon evolution equation.

The authors of \cite{Yang:2024hsj} derived a new set of evolution equations for the classical DGLAP dynamics based on the Abelian decomposition of QCD. 
The new evolution equations describe the dynamical behavior of two types of gluons separately. The authors found that the ratio of chromons to nurons remains
approximately 3:1 throughout the evolution process. The authors presented this as a striking result and concluded that the physics underlying this effect
requires further study, both in the evolution equations themselves and within the framework of the Abelian decomposition of QCD.
A central consistency requirement is that the two distributions $f_N$ (the nuron) and $f_C$ (the chromon) sum up exactly to the standard gluon distribution, $f_N+f_C=f_g$, so that all inclusive observables, in particular the DIS structure function $F_2$, remain identical to those of the conventional DGLAP analysis. The additional degree of freedom---the $N/C$ color content of the gluon---is then driven by the evolution to a universal ratio $f_N/f_C=1/3$ (equivalently $f_C/f_N=3:1$), independently of the initial conditions, and is invisible to inclusive measurements.

A standard way to study the $x$ behavior of PDFs
is to compare the data
with the numerical solution to the DGLAP
equations \cite{DGLAP} by fitting the parameters of
$x$-profile of partons at some initial $Q_0^2$ and
QCD scale $\Lambda_{\rm QCD}$ \cite{fits,Ourfits}.
However, for the purpose of analyzing exclusively the
small-$x$ region, there is the alternative of doing a simpler analysis
by using some of the existing analytical solutions to DGLAP equations
in the small-$x$ limit \cite{BF1,Q2evo,Cvetic1}.
Thus, the present calculations are based on the expressions \cite{Q2evo}
for PDFs obtained in the generalized double asymptotic
scaling (DAS) approximation \cite{Q2evo,Cvetic1,Kotikov:2016oqm}. The latter is connected to the asymptotic behaviour
of the DGLAP evolution discovered many years ago \cite{Rujula}. As has been shown, flat initial
conditions for DGLAP equations, applied in the generalized DAS scheme, lead to the
Bessel-like behaviour for the proton PDFs at small x.
We plan to study the DGLAP equations for both classical QCD and QCD with the Abelian decomposition at small values of $x$,
introducing their proper diagonalizations.
This makes it possible, in particular, to study the amazing result concerning the
ratio of chromons to nurons presented in \cite{Yang:2024hsj}.
In contrast to the purely numerical treatment of \cite{Yang:2024hsj}, our analytical approach makes the origin of the 3:1 ratio transparent: it follows from the diagonalization of the evolution equations, which is exact and independent of the initial conditions.

The rest of the paper is organized as follows: in Section 2 the DGLAP evolution equations 
are considered in the framework of the conventional QCD and QCD with the Abelian decomposition.
Sections 3 and 4 contain solutions of the  DGLAP equations at low $x$ for these two cases.
In Section 5 we present some numerical results and obtain the nuron and chromon densities at small $x$ region.
A summary and concluding remarks are given
in Conclusion. The results for Mellin moments of parton densities, the diagonalization of
the DGLAP equations for moments, and the main steps of the procedure for reconstructing the low $x$ PDF behaviour are considered in several Appendices.

\section{Approach} \indent

In conventional QCD\footnote{Hereafter in the paper we consider for simplicity only  the
leading order (LO) of perturbation theory (PT).} the  DGLAP
equations \cite{DGLAP} have the well-known form (see, e.g., \cite{Buras:1979yt})
\be
\frac{df_a(x,Q^2)}{d\ts} ~=~ \frac{2}{\beta_0}\,\sum_{b=s,g}\, P_{ab}(x) \otimes f_b(x)\,,~~ (a=s,g)
\label{DGLAP}
\ee
where
\be
\ts=\ln \left( \frac{a_s(Q^2_0)}{a_s(Q^2)} \right),~~a_s(Q^2)=\frac{\alpha_s(Q^2)}{4\pi}=\frac{1}{\beta_0\ln(Q^2/\Lambda^2)}\,,~~
\label{s}
\ee
and the leading coefficient $\beta_0$ of QCD $\beta$-function is
\be
\beta_0=\frac{11C_A}{3}-\frac{2n_f}{3} 
\label{beta0}
\ee
with the number $n_f$ of active quarks and
\be
C_A=3,~~C_F=\frac{4}{3} 
\label{Def}
\ee
for $SU(3)$ color group.

\noindent
The Mellin convolution of two functions $F_a(x)$ and $F_b(x)$ is represented as
\be
F_a(x)\otimes F_b(x) \equiv \int^1_x\,\frac{dy}{y}\, F_a(y)F_b(x/y)
\label{Mellin}
\ee
and the 
splitting functions $P_{ab}$ have the following form
\bea
&&P_{ss}(z)= C_F\left(\frac{1+z^2}{\overline{z}_+} +\frac{3}{2}\delta(\overline{z})\right),~~P_{sg}(z)= n_f\left(z^2+\overline{z}^2\right)\,,\nonumber \\
&&P_{gs}(z)= C_F\frac{1+\overline{z}^2}{z},~~P_{gg}(z)= 2C_A\left(\frac{z}{\overline{z}_+} +z\overline{z} +\frac{\overline{z}}{z}\right)+
\frac{\beta_0}{2}\delta(\overline{z})\,,
\label{Pab}
\eea
with $\overline{z}=1-z$ and the usual ``$+$''-prescription.

In QCD with the Abelian decomposition, the DGLAP
equations become to be (see \cite{Yang:2024hsj})
\be
\frac{df_c(x,Q^2)}{ds} ~=~ \frac{2}{\beta_0}\,\sum_{b=s,C,N}\, P_{ab}(x) \otimes f_b(x)\,,~~ (c=s,C,N)
\label{DGLAPad}
\ee
where the 
splitting function $P_{ss}$ is shown above in (\ref{Pab}) and the other
$P_{cb}$ have the following form
\bea
&&P_{sN}(z)=P_{sN}(z)=P_{sg}(z),~~ P_{Ns}(z)=\frac{1}{4}\,P_{gs}(z),~~ P_{Cs}(z)=\frac{3}{4}\,P_{gs}(z)\,,\nonumber \\
&&P_{NN}(z)=0,~~P_{CN}(z)=P_{gg}(z),~~ P_{CC}(z)=\frac{2}{3}\,P_{gg}(z),~~ P_{NC}(z)=\frac{1}{3}\,P_{gg}(z)\,,
\label{Pcb}
\eea
with $P_{sg}(z)$, $P_{gs}(z)$ and $P_{gg}(z)$ are given above in (\ref{Pab}).

\section{QCD} \indent

We begin with conventional QCD, in which the behavior of PDFs at low $x$ has been studied extensively.
It is convenient to consider QCD with $n_f$ active quarks and without quarks separately.

\subsection{The case $n_f=0$} \indent

At small $x$ values with the flat initial condition
\be
xf_a(x,Q_0^2)=A_a,~~\mbox{(hereafter $(a=s,g)$)} \,,
\label{G0}
\ee
the gluon density 
has the following form (see \cite{Q2evo})
\be
    xf_g(x,Q^2) = A_gI_0(\sigma) \; e^{-\overline d_{gg} \ts} + O(\rho),~~
  \label{G} 
\ee
where $I_{\nu}$ ($\nu=0,1$)  are the modified Bessel
function,
\be
\sigma = 2\sqrt{\left|\hat{d}_+\right| \ts \ln \left( \frac{1}{x} \right)},~~
\rho=\frac{\sigma}{2\ln(1/x)}= \sqrt{\frac{\left|\hat{d}_+\right| \ts}{\ln(1/x)}}\,,
\label{G1}
\ee
with \cite{Q2evo}
\be
\hat{d}_{gg}=-\frac{4C_A}{\beta_0},~~\overline{d}_{gg}=1+\frac{4n_f}{3\beta_0}\,,
\label{dgg}
\ee
which denote singular and regular parts in the limit $n\to1$\footnote{
We denote the singular and regular parts of a given quantity $k(n)$ in the
limit $n\to1$ by $\hat k/(n-1)$ and $\overline k$, respectively.}
(here $n$ is a variable in the Mellin space)
of the ratio $d_{gg}(n)=\gamma_{gg}(n)/(2\beta_0)$ of
the gluon-gluon anomalous dimension $\gamma_{gg}(n)$.
The main steps of the procedure for reconstructing the low $x$ PDF behaviour are considered in Appendix D.

\subsection{The case $n_f\neq 0$} \indent

The PDFs can be represented in
the form \cite{Q2evo}
\footnote{Hereafter we consider only  the singlet part of quark densities.
  The nonsinglet  quark density is negligible at low $x$.}
\be
xf_a(x,Q^2) ~=~ xf_a^{+}(x,Q^2) + xf_a^{-}(x,Q^2),~~
\label{fa}
\ee
which is determined by the diagonalizations of the Mellin moments of PDFs, which, in turn, are considered in Appendices A, B and C.
The small-$x$ asymptotic expressions for PDFs
$xf^{\pm}_a$ look like 
\begin{eqnarray}
    &&xf^{+}_g(x,Q^2) = 
       A_g^+\, I_0(\sigma) \; e^{-\overline d_{+} \ts} + O(\rho),~~(A_g^+=A_g + \frac{4}{9} A_s)\,, \nonumber \\
    &&xf^{+}_s(x,Q^2) =  A_s^+\,
\rho I_1(\sigma)  \; e^{-\overline d_{+} \ts} + O(\rho),~~(A_s^+= \frac{n_f}{9}\, A_g^+)\,, \nonumber \\
\nonumber \\
  &&xf^{-}_g(x,Q^2) = A_g^-\,
                     e^{- d_{-} \ts} \, + \, O(x),~~(A_g^-=-\frac{4}{9} A_s) \,, \nonumber \\
    &&xf^{-}_s(x,Q^2)
~=~ A_s^-\, e^{-d_{-}(1) \ts} \, + \, O(x),~~~(A_s^-= A_s) 
    \label{GSpm}
\end{eqnarray}
where
\begin{equation}
\hat{d}_+ = \hat{d}_{gg}=- \frac{12}{\beta_0},~~~
\overline d_{+} = 1 + \frac{20n_f}{27\beta_0},~~~
d_{-} = \frac{16n_f}{27\beta_0}\,.
\label{dpm}
\end{equation}
\noindent
At LO, the structure function (SF) $F_2$ of deep inelastic scattering (DIS) can be expressed through the quark density as (see \cite{Q2evo})
\be
    F_2(x,Q^2) = e \,x f_q(x,Q^2),~~
\label{F2}
\ee
where
$e=(\sum_1^{n_f} e_i^2)/n_f$ is an average charge squared ($e=5/18$ for $n_f=4$ number of active quarks) .

Since $xf_s(x,Q^2)$ depends on both $A_s$ and $A_g$, these parameters can be fitted to experimental data for $F_2$ at low $x$.
This has indeed been done in several papers (see, e.g., \cite{Cvetic1,Kotikov:2016oqm}), and we will use the results of \cite{Kotikov:2025wft} in
the present numerical analysis below.

\section{QCD with the Abelian decomposition} \indent

We now consider QCD with the Abelian decomposition. After diagonalizing (see Appendices B and C) the corresponding DGLAP equations in the Mellin moment space,
we can obtain the small-$x$ asymptotics for the corresponding parton densities. As in the case of conventional QCD,
we consider the cases with and without quarks separately.

\subsection{The case without  quarks} \indent

At small $x$ values with the flat initial condition
\be
xf_b(x,Q_0^2)=A_b,~~\mbox{(hereafter $(b=C,N)$)} \,,
\label{CN0}
\ee
where the indices $C$ and $N$ denote chromons and nurons, respectively.

\noindent
The parton densities can be expressed as
\be
xf_b(x,Q^2) ~=~ xf_b^{+}(x,Q^2) + xf_b^{0}(x,Q^2),~~
\label{fb}
\ee
\noindent
The small-$x$ asymptotic expressions for the parton densities
$xf^{\pm}_b$ can be represented in the form
\begin{eqnarray}
    &&xf^{+}_C(x,Q^2) = 
       A_C^+\, I_0(\sigma) \; e^{-\overline d_{gg} \ts} + O(\rho),~~\left(A_C^+=\frac{3}{4}(A_C + A_N)=\frac{3}{4}A_g\right)\,, \nonumber \\
    &&xf^{+}_N(x,Q^2) =  A_N^+\,
I_0(\sigma)  \; e^{-\overline d_{gg} \ts} + O(\rho),~~\left(A_N^+= \frac{1}{3}\, A_C^+\right)\,, \nonumber \\
  &&xf^{0}_C(x,Q^2) = A_C^0\,  J_0(\sigma_0) \; e^{-\overline d_{0} \ts} + O(\rho),~~\left(A_C^0=\frac{1}{4}(A_C -3 A_N)\right)\,, \nonumber \\
    &&xf^{0}_N(x,Q^2)= A_N^0\,  J_0(\sigma_0) \; e^{-\overline d_{0} \ts} + O(\rho),~~\left(A_N^0=-A_C^0\right)\,, 
    \label{CNp0}
\end{eqnarray}
where $J_{\nu}$ ($\nu=0,1$)  are the usual Bessel functions and
\be
  \sigma_0 = \frac{1}{\sqrt{3}}\,\sigma,~~
  \overline d_{0} = -\frac{1}{3}\, \overline d_{gg} \,.
  \label{dp0}
\ee
\noindent
For small values of $x$ (and rather large values of $Q^2$), for which $\sigma$ has large values, the Bessel function $J_0(\sigma_0)$ has an oscillating behavior.
Thus, it is suppressed in this area compared to $I_0(\sigma_0)$, which, in turn, is growing as $e^{\sigma}$ (see section 5 and the discussions therein).
In this case, the ratio is
\be
\frac{xf_N(x,Q^2)}{xf_C(x,Q^2) } \approx \frac{xf^{+}_N(x,Q^2)}{xf^{+}_C(x,Q^2) } = \frac{1}{3}
 \label{rNC}
\ee
independently of the initial conditions $A_N$ and $A_C$. This was discovered recently (see \cite{Yang:2024hsj}), when performing the numerical evolution
of DGLAP for the parton densities of $xf_N(x,Q^2)$ and $xf_C(x,Q^2)$.
Moreover, the following relation
\be
xf_g(x,Q^2) ~=~ xf_C(x,Q^2) + xf_N(x,Q^2)
\label{gC+N}
\ee
should be correct (see \cite{Yang:2024hsj} and discussions therein).

Now we check it.
The ``$0$''-component of $xf_g(x,Q^2)$ is zero, since $A_N^0+A_C^0=0$.
So, we study the ``$+$''-component. It has the following form
\be
xf_g(x,Q^2) ~=~ xf_g^+(x,Q^2)= xf^{+}_C(x,Q^2)+xf^{+}_N(x,Q^2)=(A_C^+ + A_N^+)\, I_0(\sigma) \; e^{-\overline d_{gg} \ts},
\label{gC+N+}
\ee
which agrees exactly with (\ref{G}), because (see Eq. (\ref{CNp0}))
\be
A_C^+ + A_N^+=A_C + A_N=A_g\,.
\label{AgAC+AN}
\ee

\subsection{The case with  quarks} \indent

In the case, the parton densities can be represented as the sum of three parts:
\be
xf_c(x,Q^2) ~=~ xf_c^{+}(x,Q^2) + xf_c^{0}(x,Q^2) + xf_c^{-}(x,Q^2),~~(c=s,C,N)\,.
\label{fc}
\ee
with the flat initial conditions shown in (\ref{G0}) and (\ref{CN0}).
The small-$x$ asymptotic expressions for the PDFs
$xf^{i}_c$ $(i=+,0,-)$ look like
\begin{eqnarray}
    &&xf^{+}_C(x,Q^2) = 
       \hat{A}_C^+\, I_0(\sigma) \; e^{-\overline d_{+} \ts} + O(\rho),~~\left(\hat{A}_C^+=\frac{3}{4}(A_C + A_N+ \frac{4}{9} A_s)\right)\,, \nonumber \\
    &&xf^{+}_N(x,Q^2) =  \hat{A}_N^+\,
I_0(\sigma)  \; e^{-\overline d_{gg} \ts} + O(\rho),~~\left(\hat{A}_N^+= \frac{1}{3}\, \hat{A}_C^+\right)\,, \nonumber \\
 &&xf^{+}_s(x,Q^2) =  \hat{A}_s^+\,
\rho I_1(\sigma)  \; e^{-\overline d_{+} \ts} + O(\rho),~~\left(\hat{A}_s^+= \frac{f}{9}(A_C + A_N+ \frac{4}{9} A_s)\right)\,, \nonumber \\
  &&xf^{0}_C(x,Q^2) = A_C^0\,  J_0(\sigma_0) \; e^{-\overline d_{0} \ts} + O(\rho),~~\left(A_C^0=\frac{1}{4}(A_C -3 A_N)\right)\,, \nonumber \\
    &&xf^{0}_N(x,Q^2)= A_N^0\,  J_0(\sigma_0) \; e^{-\overline d_{0} \ts} + O(\rho),~~\left(A_N^0=-A_C^0\right)\,, \nonumber \\
 &&xf^{0}_s(x,Q^2)=0 \,, \nonumber \\
 &&xf^{-}_C(x,Q^2) = A_C^-\,
                     e^{- d_{-} \ts} \, + \, O(x),~~(A_C^-=-\frac{1}{3} A_s) \,, \nonumber \\
 &&xf^{-}_N(x,Q^2) = A_N^-\,
                     e^{- d_{-} \ts} \, + \, O(x),~~(A_N^-=\frac{1}{3} A_C^-=-\frac{1}{9} A_s) \,, \nonumber \\
    &&xf^{-}_s(x,Q^2)
~=~ A_s^-\, e^{-d_{-}(1) \ts} \, + \, O(x),~~~(A_s^-= A_s)   
    \label{CNsp0m}
\end{eqnarray}
\noindent
As it was already discussed in the previous subsection,
for small values of $x$ (and fairly large values of $Q^2$, for which $\sigma$ has large values), the Bessel function $J_0(\sigma_0)$ oscillates.
It is suppressed in this area compared to $I_0(\sigma_0)$.
In this case, the ratio is
\be
\frac{xf_N(x,Q^2)}{xf_C(x,Q^2) } \approx \frac{xf^{+}_N(x,Q^2)+xf^{-}_N(x,Q^2)}{xf^{+}_C(x,Q^2)+xf^{-}_C(x,Q^2) } = \frac{1}{3}
 \label{rNCpm}
\ee
independently of the initial conditions $A_N$, $A_C$ and $A_s$.
Thus, the contribution of the quark density does not distort the result (\ref{rNC}) obtained in the previous subsection.
As we have already noted, the result (\ref{rNCpm}) was already observed earlier (see \cite{Yang:2024hsj}), when studying the numerical evolution
of the DGLAP equations for parton densities $xf_N(x,Q^2)$ and $xf_C(x,Q^2)$.

Now, as was done in the previous subsection, we check Eq. (\ref{gC+N}). `The $0$"-component of $xf_g(x,Q^2)$ is zero,
since $A_N^0+A_C^0=0$ and, thus, $f_g^0(x,Q^2)=0$.
So, we only need to examine the components `$+$` and '$-$'. They can be represented in the following form
\bea
&&xf_g^+(x,Q^2) ~=~  xf^{+}_C(x,Q^2)+xf^{+}_N(x,Q^2)=(A_C^+ + A_N^+)\, I_0(\sigma) \; e^{-\overline d_{+} \ts}, \nonumber \\
&&\left(A_C^+ + A_N^+=\frac{3}{4}A_g^+ + \frac{1}{4}A_g^+=A_g^+\right)\,, \nonumber \\
&&xf_g^-(x,Q^2) ~=~  xf^{-}_C(x,Q^2)+xf^{-}_N(x,Q^2)=(A_C^- + A_N^-)\, e^{- d_{-} \ts},~~ \nonumber \\
&&\left(A_C^- + A_N^-=-\frac{1}{3}A_s - \frac{1}{9}A_s=-\frac{4}{9}A_s=A_g^-\right)\,,
\label{gCpmpm}
\eea
which is exactly equal the corresponding results in (\ref{GSpm}).

At LO, the DIS SF $F_2$ is expressed through the quark density $xf_s(x,Q^2)$ (see Eq. (\ref{F2}) above).
Since $xf_s(x,Q^2)$ depends on the sum of $A_N$ and $A_C$ (see Eq. (\ref{CNsp0m}) above) , the $A_N$ and $A_C$ values cannot be determined separately
from experimental data for the SF $F_2$ al low $x$.

However, with rather large values of $Q^2$ and $x\leq 10^{-4}$, the contribution of the`$0$' component  becomes strongly suppressed
(for details, see the next Section), and $xf_C(x,Q^2)$ and $xf_N(x,Q^2)$ are fixed exactly as $xf_C(x,Q^2)=(3/4)xf_g(x,Q^2)$ and
$xf_N(x,Q^2)=(1/4)xf_g(x,Q^2)$ using $xf_g(x,Q^2)$ from (\ref{fa}) and (\ref{GSpm}) and $A_g=1.13\pm 0.01$, which in turn is
defined in \cite{Kotikov:2025wft}. Note that these results occur regardless of the initial conditions $A_N$ and $A_C$.

\section{Results} \indent

\begin{figure}[t]
\centering
\includegraphics[width=0.49\textwidth]{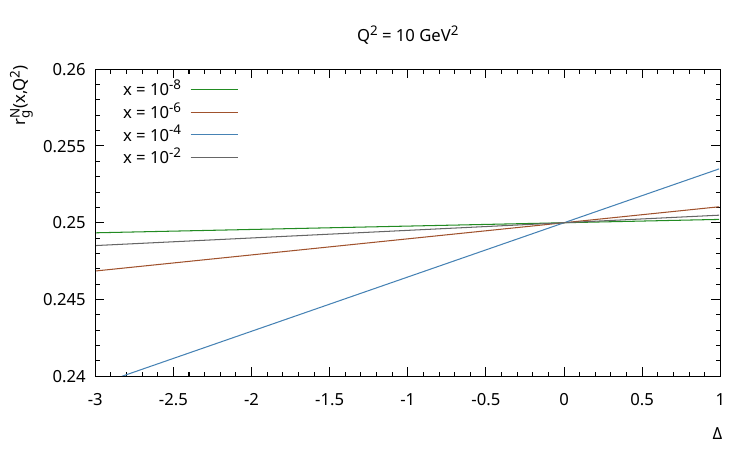}
\includegraphics[width=0.49\textwidth]{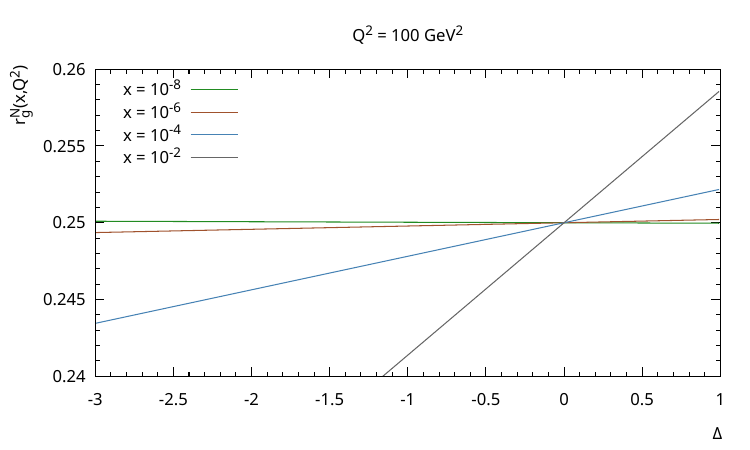}
\includegraphics[width=0.49\textwidth]{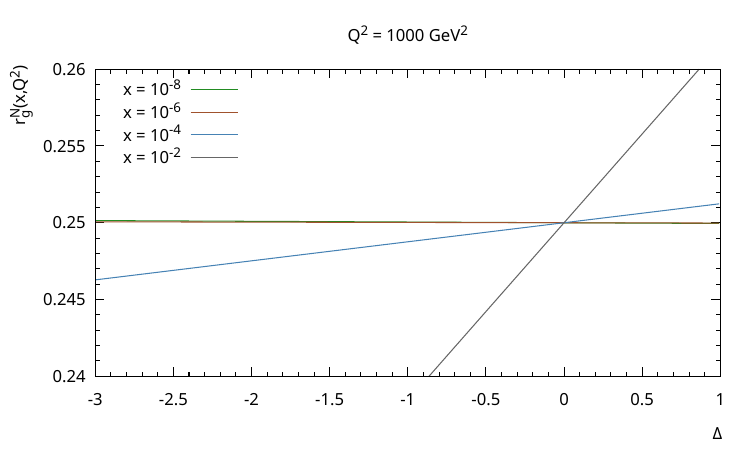}
\includegraphics[width=0.49\textwidth]{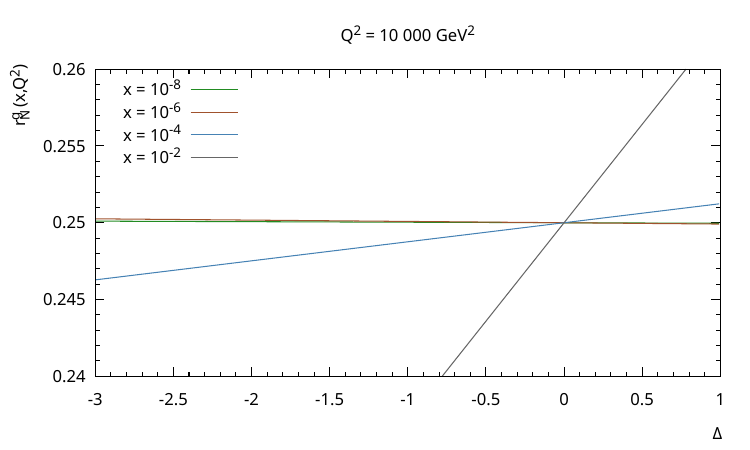}
\caption{$r^N_g(x,Q^2)$ as a function of $\Delta$ for different values of $x$ and $Q^2$.}
  \label{RNg}
\end{figure}

\begin{figure}[t]
\centering
\includegraphics[width=0.49\textwidth]{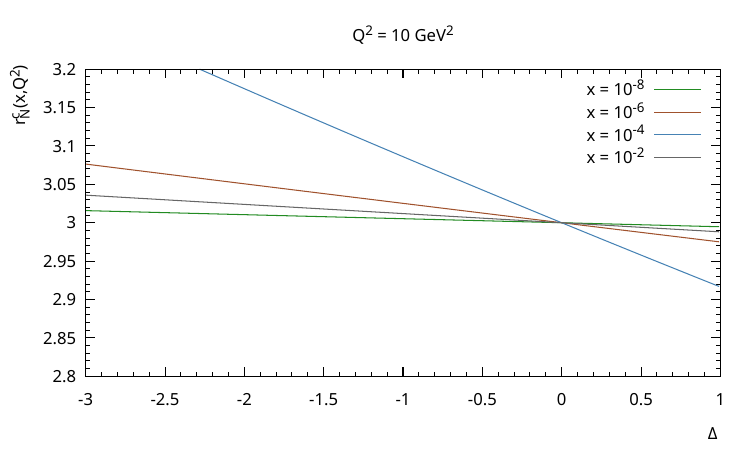}
\includegraphics[width=0.49\textwidth]{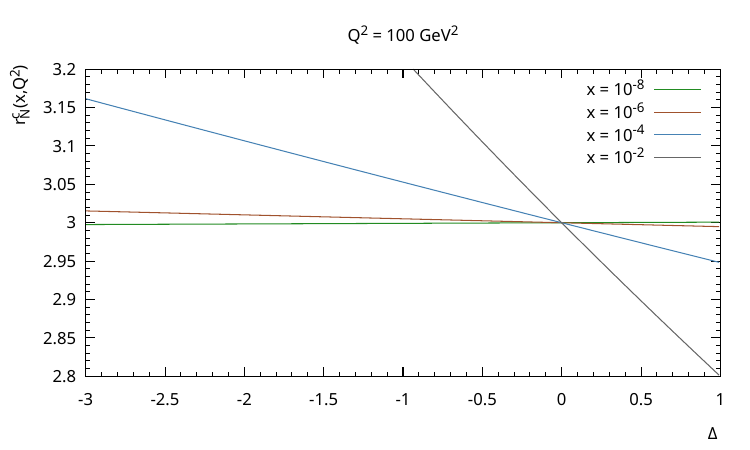}
\includegraphics[width=0.49\textwidth]{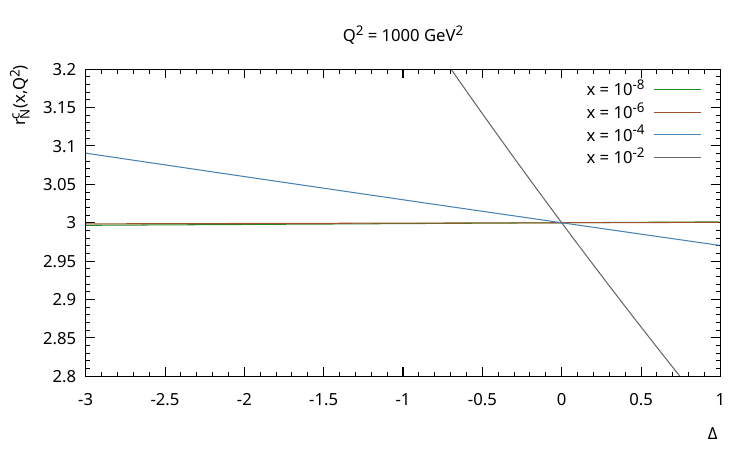}
\includegraphics[width=0.49\textwidth]{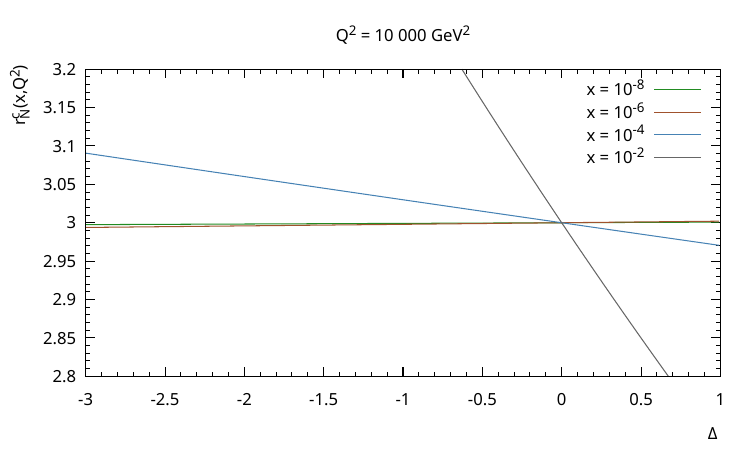}
\caption{$r^C_N(x,Q^2)$ as a function of $\Delta$ for different values of $x$ and $Q^2$.}
  \label{rCN}
\end{figure}

We now present a numerical analysis based on the results (\ref{fc}), (\ref{CNsp0m}) and (\ref{gCpmpm}) obtained above.

As discussed in the previous section,
for small values of $x$ (and rather large values of $Q^2$ for which $\sigma$ has large values), the Bessel function $J_0(\sigma_0)$ fluctuates
rapidly and, thus, should lead to a negligible contribution. Unfortunately, the area with rapid fluctuations is reached only at very low values of
$x$ and rather large values of $Q^2$.
Note that this region requires so low values of $x$, which are difficult achieved experimentally. It can be done in some processes at LHC,
where the accuracy of experimental data is very high (see \cite{Chiefa:2025loi} and references therein), but the cross-sections
in hadron-hadron collisions contain Mellin convolution of parton densities and, thus, it seems, that the fluctuations cannot be seen.

Another important process is the ultrahigh-energy neutrino-nucleon deep-inelastic scattering, where the total cross-section $\sigma^{\nu N}$ depends on
parton densities themselves. Moreover, the coefficient in the front of parton densities have a special form \cite{Illarionov:2011wc}
(see also \cite{Fiore:2005wf}), which leads to
a proportionality between  the total cross-section $\sigma^{\nu N}$ and PDFs, depending on $(\tilde{x},M_V^2)$ with $\tilde{x}=M_V^2/\hat{s}$.
where $M_V$ is the
intermediate-boson mass and $\hat{s}$ is the square of the center-of-mass energy. The coefficient in the PDF front depends on the asymptotic
low-$x$ behavior of PDFs. It contains an additional $\sqrt{ln s}$ is PDFs have Bessel-like behaviour as considered in the previous Section.
This relative simplicity of the total cross-section $\sigma^{\nu N}$ partly compensates for the difficulty of obtaining experimental data in this region
(see, for example, Ref. \cite{IceCube:2025ewu} and discussions therein). So, it seems,
that  the fluctuations cannot be seen here, too.

\begin{figure}[t]
\centering
\includegraphics[width=0.68\textwidth]{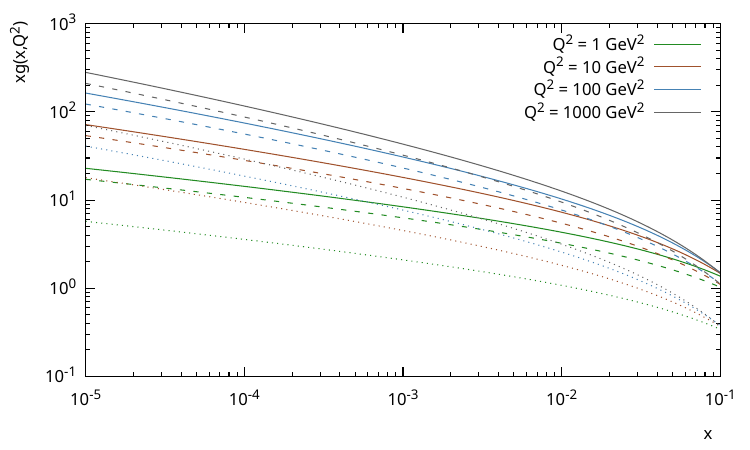}
\caption{Gluon $f_g(x,Q^2)$, chromon $f_C(x,Q^2)$ and nuron $f_N(x,Q^2)$ densities in a proton calculated as functions of $x$ and $Q^2$ at $\Delta=0$
and shown by the solid, dashed and dotted curves, respectively.
} 
  \label{fig:fNC}
\end{figure}

We now study the contribution of the ``$0$''-component at small values of $x$ between $10^{-8}$ and  $10^{-2}$ 
and $Q^2$ values between $10$ GeV$^2$ and  $10^4$ GeV$^2$. To this end, we introduce the new parameter $\Delta$ in the form
\be
A_C=3A_N+\Delta\,
\label{Delta}
\ee
and, thus,
\be
A_N=\frac{1}{3}\,(A_C-\Delta)\,.
\label{Delta1}
\ee
\noindent
From Eqs. (\ref{Delta}) and (\ref{Delta1}) we have for $A_g= A_C+A_N$:
\be
A_g=4A_N+\Delta\,~~\mbox{and}~~ A_g=\frac{1}{3}\,(4 A_C-\Delta)\,.
\label{Delta2}
\ee

\noindent
Since the parton densities at LO support a probabilistic interpretation, the values $A_g=A_C=A_N\geq 0$ and, thus, from (\ref{Delta2}) we
obtain the domain of applicability for the parameter $\Delta$ as follows
\be
-3A_g \leq \Delta \leq A_g\,.
\label{DeltaRange}
\ee

\noindent
Consider the following ratios
\bea
&&r^N_g(x,Q^2)=\frac{xf_N(x,Q^2)}{xf_g(x,Q^2)}=\frac{1}{4}\,\bigl(1-R(x,Q^2)\,\Delta \bigr),~~\nonumber \\
&&r^C_g(x,Q^2)=\frac{xf_C(x,Q^2)}{xf_g(x,Q^2)}=\frac{3}{4}\,\bigl(1+R(x,Q^2)\,\Delta \bigr),~~~\nonumber \\
&&r^C_N(x,Q^2)=\frac{xf_C(x,Q^2)}{xf_N(x,Q^2)}= 3\,\frac{\bigl(1+R(x,Q^2)\,\Delta \bigl)}{\bigl(1-R(x,Q^2)\,\Delta \bigr)}\,,
\label{rNgR}
\eea
where
\be
R(x,Q^2)=\frac{J_0(\sigma_0) e^{-\overline{d}_0 \ts}}{xf_g(x,Q^2)}
\label{R}
\ee
with the $\Delta$ parameter, which lies in the following range
\be
-3 \leq \Delta \leq 1\,,
\label{DeltaNorm}
\ee
since the value of $A_g$ is close to 1 (see \cite{Kotikov:2025wft}).

The results for the ratio $r^N_g$ are shown in Fig. \ref{RNg}.
As can be seen, the maximum deviation from the value of $0.25$ occurs at $\Delta=-3$.
The results for $x=10^{-8}$ show that the contribution from nonzero values of $\Delta$ is very small
and decreases with increasing values of $Q^2$. In the case of $x=10^{-6}$, the results are similar, they amount to
about $1\%$ at $Q^2=10$ GeV$^2$ and decrease with increasing values of $Q^2$.
For $x=10^{-4}$, the deviation decreases monotonously from $4\%$ at $Q^2=10$GeV$^2$ to $1\%$ at $Q^2=10^4$GeV$^2$. 
For $x=10^{-2}$, an oscillating pattern is visible for the deviation due to the nonzero value of $\Delta$.
Indeed, the deviation is small at $Q^2=10$GeV$^2$ and becomes large at large values of $Q^2$. This is due to the fact that
for $Q^2=10$GeV$^2$, the Bessel function $J_0(\sigma_0)$ is close to zero and deviates from zero for large values of $Q^2$.

The results for the ratio $r^C_g$ are similar to the results for $r^N_g$, but opposite in sign. Therefore, we do not show them here.

The results for the ratio $r^C_N$ are shown in Fig. \ref{rCN}. They are similar to those shown in Fig. \ref{RNg}, but the
deviation is greater and opposite in sign. The deviation is greater because $\Delta$ is present in both the numerator and denominator
of $r^C_N$ and with opposite signs (see (\ref{rNgR})).
The results for $x=10^{-8}$ and $x=10^{-6}$ show that for $Q^2=10$GeV$^2$, the contribution of nonzero values of $\Delta$ is
small (about $3\%$ for $x=10^{-6}$ and $0.5\%$ for $x=10^{-8}$) and decreases strongly with increasing values of $Q^2$. 
For $x=10^{-4}$, the deviation decreases monotonously from $10\%$ at $Q^2=10$GeV$^2$ to $3\%$ at $Q^2=10$GeV$^2$ and approximately
$1\%$ at $Q^2=10^3$GeV$^2$ and $Q^2=10^4$GeV$^2$.
For $x=10^{-2}$, the deviation is small at $Q^2=10$ GeV$^2$ and becomes large at large values of $Q^2$. The reason is the same as in the
case of the $r^N_g$ ratio discussed above.
As can be seen in Fig. \ref{RNg}, our results for $r^C_N$ is completely consistent with the results obtained in \cite{Yang:2024hsj}.

 When $\Delta=0$, we can exactly determine the magnitudes $A_N$ and $A_C$ as 
\be
A_N=\frac{1}{4}\,A_g,~~A_C=\frac{3}{4}\,A_g\,.
\label{AN}
\ee
which are shown on Fig. \ref{fig:fNC}. With the positive values of $\Delta$ the contribution of nuron density will be larger and the contribution of
chromon density smaller. With the negative values of $\Delta$ the situation is reversed. For example, for $\Delta=A_g/2$, we have that
the contribution of nurons decreases twice compared with the case  $\Delta=0$, i.e.$A_N=A_g/8$. Correspondingly,  $A_C=7A_g/8$.
For  $\Delta=-A_g$, we see that the contributions of nurons and chromons become to be same since $A_N=A_C=A_g/2$.

\section{Conclusion}

Using a set of DGLAP equations obtained by the authors of \cite{Yang:2024hsj} in QCD with the Abelian decomposition, we studied the behavior
at small $x$ of densities of nurons and chromons both individually and together with quarks.
By accurately diagonalizing the DGLAP equations, we found that there are three components
that evolve independently (we call them components `$+$", `$0$' and `$-$') in the general case when quarks are involved in the analysis.
The components `$+$' and `$-$' are contained in the density of nurons and chromons with coefficients of $1/4$ and $3/4$, respectively, by
relative to the corresponding gluon density components.
This precisely confirms the conclusion of the authors of the paper \cite{Yang:2024hsj} that the ratio of chromons to nurons remains
approximately 3:1 at the small $x$ values throughout the entire process of evolution. This ratio does not depend on the initial conditions
of the densities of chromons, nurons, and quarks.

The structure of the `$0$' component is completely different. It contains the Bessel function $J_0(\sigma)$ and thus has oscillation properties.
For very small values of $x$ (and rather large values of $Q^2$) for which $\sigma$ has large values, the Bessel function $J_0(\sigma_0)$
fluctuates rapidly and, thus, this should lead to a negligible contribution. Unfortunately, the area with rapid fluctuations is reached
only at very low values of $x$ and rather large values of $Q^2$.
As discussed in the previous Section, it seems that fluctuations will be difficult to observe experimentally.

Moreover, the value of the  `$0$` component is proportional to $A_c-3A_N$ and is completely zero when the ratio of chromons to nurons is 3:1.
We studied the contribution of the `$0$` component to the densities of nurons and chromons in the general case and found that at low values of $x$
its contribution decreases with decreasing $x$, as $Q^2$ increases.

In the case when $A_c=3A_N$, the contribution of the `$0$` component is zero, and we obtained the exact values of the density of nurons and
chromons $A_C=2A_g/3$ and $A_N=A_g/3$, with $A_g=1.13\pm 0.01$, obtained in \cite{Kotikov:2025wft} by fitting H1$\&$ZEUS experimental data \cite{Aaron:2009aa}
at low values of $x$.
In the case of a nonzero contribution of the`$0$' component, we estimated the changes in these densities,
which are quite small at $x\leq 10^{-4}$.\\

\begin{acknowledgments}
The work of L.P.Z. and P.M.Z. was supported by the National Key R\&D Program of China Grant No.~2024YFE0109802\allowbreak{} and by the National Natural Science Foundation of China (Grants No.~12675193, No.~12175320 and No.~12375084).
A.V.K and A.V.L are grateful to School of Physics and Astronomy, Sun Yat-sen University,
where the paper was completed, for support and warm hospitality.
One of us (A.V.K.) was also supported by the Russian Science Foundation grant No. 25-22-00576.
\end{acknowledgments}

\appendix

\section{Mellin moment space}
\def\theequation{A\arabic{equation}}
\setcounter{equation}{0}

In conventional QCD, the DGLAP
equations in Mellin moment space have the simple form
\be
\frac{df_a(n,Q^2)}{d\ts} ~=~ -\frac{1}{2\beta_0}\,\sum_{b=s,g}\, \gamma_{ab}(n) f_b(n,Q^2)\,,~~ (a=s,g)
\label{DGLAPM}
\ee
where $s$ is given in (\ref{s}) of the main text and the PDF moments $f_a(n,Q^2)$ and anomalous dimensions (ADs) $\gamma_{ab}(n)$ are defined as
\be
f_a(n,Q^2)=\int_0^1\,x^{n-1}\,f_a(x,Q^2),~~\gamma_{ab}(n)=-\frac{1}{4}\,\int_0^1\,x^{n-1}\,P_{ab}(x,Q^2)\,.
\label{AD}
\ee

 The LO ADs $\gamma_{ab}(n)$ have the well-known form
\bea
\aligntwo\gamma_{ss}(n)= 8C_F\left(S_1(n)-\frac{3}{2}-\frac{1}{2n(n+1)}\right),~\gamma_{sg}(n)= -4n_f\frac{n^2+n+2}{n(n+1)(n+2)}\,,\nonumber \\
\aligntwo\gamma_{gs}(n)= -4C_F\frac{n^2+n+2}{n(n^2-1)},~\gamma_{gg}(n)= 8C_A\left(S_1(n)-\frac{1}{n(n-1)} -\frac{1}{(n+1)(n+2)}\right)-2\beta_0,~~~~~
\label{ADab}
\eea
with $S_1(n)=\sum_{m=1}^n\,1/m$. 

The small $x$ range, considered in the present paper, corresponds to $n \to 1$. Taking $n=1+\omega$, we rewrite $\gamma_{ab}(n)$ as
\bea
&&\gamma_{ss}(n)=O(\omega),~~\gamma_{sg}(n)=-\frac{8n_f}{3}+O(\omega)\,,\nonumber \\
&&\gamma_{gs}(n)=-8C_F\left(\frac{1}{\omega}-\frac{3}{4}\right)+O(\omega),~~\gamma_{gg}(n)=-8C_A\left(\frac{1}{\omega}-\frac{33+2n_f}{36}
\right)+O(\omega)\,.~~~
\label{ADab1}
\eea

Note that Eq. (\ref{DGLAPM}) can be rewritten in the matrix form as
\be
\frac{d\vec{f}(n,Q^2)}{d\ts} ~=~ -\frac{1}{2\beta_0}\,\hat{\gamma}\,\vec{f}(n,Q^2),
\label{DGLAPMat}
\ee
where
\be
\vec{f}(n)=\left(\begin{array}{c}
f_{g}(n)\\
f_s(n)
\end{array}\right),~~\hat{\gamma}(n)=\left(\begin{array}{cc}
\gamma_{gg}(n)&\gamma_{gg}(n)\\
\gamma_{sg}(n)&\gamma_{ss}(n)
\end{array}\right)\,.
\label{vec}
\ee

In QCD with the Abelian decomposition, the DGLAP
equations for Mellin moments become to be (see \cite{Yang:2024hsj})
\be
\frac{df_c(n,Q^2)}{d\ts} ~=~ \frac{2}{\beta_0}\,\sum_{b=s,C,N}\, \gamma_{ab}(n) f_b(n,Q^2)\,,~~ (c=s,C,N)
\label{DGLAPMab}
\ee
where the 
AD $\gamma_{ss}$ is shown above in (\ref{ADab}) and (\ref{ADab1}) and the other
$\gamma_{cb}$ have the following form  \cite{Yang:2024hsj}
\bea
&&\gamma_{sN}(n)=\gamma_{sN}(n)=\gamma_{sg}(z),~~\gamma_{Ns}(n)=\frac{1}{4}\,\gamma_{gs}(n),~~
\gamma_{Cs}(n)=\frac{3}{4}\,\gamma_{gs}(n)\,,\nonumber \\
&&\gamma_{NN}(n)=0,~~\gamma_{CN}(n)=\gamma_{gg}(n),~~\gamma_{CC}(n)=\frac{2}{3}\,\gamma_{gg}(n),~~\gamma_{NC}(n)=\frac{1}{3}\,\gamma_{gg}(n)\,,
\label{ADcb}
\eea
where $\gamma_{sg}(n)$, $\gamma_{gs}(n)$ and $\gamma_{gg}(n)$ are given above in (\ref{ADab}) and (\ref{ADab1}).

Note that Eq. (\ref{DGLAPMab}) can be rewritten in the matrix form (\ref{DGLAPMat}) with
\be
\vec{f}(n)=\left(\begin{array}{c}
f_{C}(n)\\f_{N}(n)\\
f_s(n)
\end{array}\right),~~\hat{\gamma}(n)=\left(\begin{array}{ccc}
\gamma_{CC}(n)&\gamma_{CN}(n)&\gamma_{Cs}(n)\\
\gamma_{NC}(n)&\gamma_{NN}(n)&\gamma_{Ns}(n)\\
\gamma_{sC}(n)&\gamma_{sN}(n)&\gamma_{ss}(n)
\end{array}\right)\,.
\label{vec_ab}
\ee

\section{Diagonalization of $\hat{\gamma}(n)$}
\def\theequation{B\arabic{equation}}
\setcounter{equation}{0}

To diagonalize the DGLAP equations (\ref{DGLAPMat}), we must first diagonalize the corresponding AD matrices $\hat{\gamma}(n)$.
As it was done in the main text, it is convenient to consider the cases of ordinary QCD and QCD with the Abelian decomposition separately.

\subsection{QCD}

Now we construct the matrix $\hat{U}$ and the inverse one $\hat{U}^{-1}$, which diagonalize the matrix $\hat{\gamma}(n)$, i.e.
\be
\hat{U}^{-1}\hat{U}=1,~~\hat{U}^{-1}\hat{\gamma}\hat{U}=\left(\begin{array}{cc}
\lambda_{+}&0\\
0&\lambda_{-}
\end{array}\right)
\label{UU-1}
\ee

Firstly consider the characteristic equation
\be
\det(\hat{\gamma}-\lambda I)=\sum_{k=0}^2\, a_k\lambda^k=0\,
\label{det}
\ee
 with unit matrix $I$ and find the eigenvalues $\lambda_{\pm}$. Here
\be
a_2=1,~~-a_1=\gamma_{gg}(n)+\gamma_{ss}(n),~~a_0=\det(\hat{\gamma})=\gamma_{gg}(n)\gamma_{ss}(n)-\gamma_{gs}(n)\gamma_{sg}(n)\,.
\label{ai}
\ee

The solution of Eq. (\ref{det}) is well-known:
\be
\lambda_{\pm}=\frac{a_1\pm d}{2}\,,
\label{lambda_pm}
\ee
with
\bea
d^2=a_1^2-4a_0&=&(\gamma_{gg}(n)+\gamma_{ss}(n))^2-4\gamma_{gg}(n)\gamma_{ss}(n)+4\gamma_{gs}(n)\gamma_{sg}(n)\nonumber \\
&=&(\gamma_{gg}(n)-\gamma_{ss}(n))^2+4\gamma_{gs}(n)\gamma_{sg}(n)\,.
\label{d}
\eea

To construct the eigenvectors $\vec{\Psi}_{\pm}$, we use the following equation
\be
\bigl(\hat{\gamma}-\lambda_{\pm} I\bigr)\vec{\Psi}_{\pm}=\left(\begin{array}{cc}
\gamma_{gg}(n)-\lambda_{\pm}&\gamma_{gg}(n)\\
\gamma_{sg}(n)&\gamma_{ss}(n)-\lambda_{\pm}
\end{array}\right)\vec{\Psi}_{\pm}=0
 \label{Psi_pm}
\ee
and after simple algebra obtain 
\be
\vec{\Psi}_{\pm}=\left(\begin{array}{c}
\Psi_{\pm}\\
b_{\pm}(n)\Psi_{\pm}
\end{array}\right),~~b_{\pm}(n)=\frac{\gamma_{sg}(n)}{\lambda_{\pm}-\gamma_{ss}(n)}\,
 \label{b_pm}
\ee
with arbitrary values of $\Psi_{\pm}$.

At $n=1+\omega$, we have
\be
\lambda_{+}=\gamma_{gg}\left(1+\frac{4n_f}{81}
  \omega\right),~~\lambda_{-}=-\frac{4n_f}{81}\,
\omega\,\gamma_{gg},~~b_{+}=\frac{n_f\omega}{9},~~
b_{-}=-\frac{9}{4}\,.
 \label{b_pm.1}
 \ee

 The matrix $\hat{U}$ is constructed with help of the eigenvectors $\vec{\Psi}_{\pm}$ as
 \be
\hat{U}=\left(\begin{array}{cc}
\Psi_{+}&\Psi_{-}\\
b_{+}(n)\Psi_{+}&b_{-}(n)\Psi_{-}
\end{array}\right)\,.
 \label{U}
\ee

The matrix $\hat{U}^{-1}$ is obtained in the standard way as
\be
\hat{U}^{-1}=\frac{adj(U)}{\det U},~~adj(U)=\left(\begin{array}{cc}
A_{11}&A_{12}\\
A_{21}&A_{22}
\end{array}\right),~~A_{ij}=(-1)^{i+j}\,M_{ij}\,,
 \label{U-1}
\ee
where $M_{ij}$ are the minors of the matrix $\hat{U}$.

In the present case,
\be
\det \hat{U}=(b_{-}-b_{+})\Psi_{+}\Psi_{-},~~M_{11}=b_{-}\Psi_{-},~~M_{12}=b_{+}\Psi_{+}~~M_{21}=\Psi_{-},~~M_{22}=\Psi_{+}
 \label{detU}
 \ee
 and
 \be
 \hat{U}^{-1}=\frac{1}{(b_{-}-b_{+})\Psi_{+}\Psi_{-}}\left(\begin{array}{cc}
b_{-}(n)\Psi_{-}&-\Psi_{-}\\
-b_{+}(n)\Psi_{+}&\Psi_{+}
\end{array}\right)\,.
 \label{U-1.1}
\ee

 \subsection{QCD with the Abelian decomposition but without quarks}

 In the case, the matrix $\hat{U}$ and the inverse one $\hat{U}^{-1}$, which diagonalize the matrix $\hat{\gamma}(n)$
can be represented  in the form (\ref{UU-1}) with the replacement $\lambda_{-} \to \lambda_{0}$.
 
Consider the characteristic equation
\be
\det(\hat{\gamma}-\lambda I)=\sum_{k=0}^2\, a_k\lambda^k=0\,
\label{det_ab}
\ee
and find the eigenvalues $\lambda_{i}$ (in this subsection $i=(+,0))$. Here
\be
a_2=1,~~-a_1=\gamma_{CC}(n)=\frac{2}{3}\,\gamma_{gg}(n),~~a_0=-\gamma_{CN}(n)\gamma_{NC}(n)=-\frac{1}{3}\,\gamma^2_{gg}(n)\,.
\label{ai_ab}
\ee

The solution of Eq. (\ref{det_ab}) is
\be
\lambda_{+}=\frac{a_1+d}{2},~~\lambda_{0}=\frac{a_1-d}{2}\,,
\label{lambda_ab}
\ee
with
\be
d^2=a_1^2-4a_0 = \gamma^2_{CC}(n)+4\gamma_{CN}(n)\gamma_{NC}(n)=\frac{16}{9}\,\gamma_{gg}(n)\,.
\label{d_ab}
\ee

So, we have
\be
\lambda_{+}(n)=\gamma_{gg}(n),~~\lambda_{-}(n)=-\frac{1}{3}\,\gamma_{gg}(n),
\label{lambda_ab1}
\ee

To construct the eigenvectors $\vec{\Psi}_{i}$ we use the following equation
\be
\bigl(\hat{\gamma}-\lambda_{i} I\bigr)\vec{\Psi}_{i}=\left(\begin{array}{cc}
\gamma_{CC}(n)-\lambda_{i}&\gamma_{CN}(n)\\
\gamma_{NC}(n)&-\lambda_{i}
\end{array}\right)\vec{\Psi}_{i}=0,~~(i=+,0)\,.
 \label{Psi_pm_ab}
\ee
and after simple algebra obtain 
\be
\vec{\Psi}_{i}=\left(\begin{array}{c}
\Psi_{i}\\
b_{i}\Psi_{i}
\end{array}\right),~~b_{+}=\frac{1}{3},~~b_{-}=-1\,.
 \label{b_pm_ab}
\ee
with arbitrary values of $\Psi_{i}$.
Repeating calculation in the previous subsection, we have
\be
\hat{U}=\left(\begin{array}{cc}
\Psi_{+}&\Psi_{0}\\
b_{+}\Psi_{+}&b_{0}\Psi_{0}
\end{array}\right)\,, ~~
\hat{U}^{-1}=\frac{1}{(b_{0}-b_{+})\Psi_{+}\Psi_{0}}\left(\begin{array}{cc}
b_{0}\Psi_{0}&-\Psi_{0}\\
-b_{+}\Psi_{+}&\Psi_{+}
\end{array}\right)\,.
 \label{U+U-1}
\ee

 \subsection{QCD with the Abelian decomposition and with quarks}
Here we consider the matrix $\hat{U}$ and the inverse one $\hat{U}^{-1}$, which diagonalize the matrix $\hat{\gamma}(n)$ in the most general case, i.e.
\be
\hat{U}^{-1}\hat{U}=1,~~\hat{U}^{-1}\hat{\gamma}\hat{U}=\left(\begin{array}{ccc}
\lambda_{+}&0&0\\
  0&\lambda_{0}&0\\
  0&0&\lambda_{-}
\end{array}\right)
\label{UU-1ac}
\ee

Consider the characteristic equation
\be
\det(\hat{\gamma}-\lambda I)=\sum_{k=0}^3\, a_k\lambda^k=0\,
\label{det_ac}
\ee
and tried to find the eigenvalues $\lambda_{j}$ $(j=+,0,-)$. Here
\bea
&&a_3=-1,~~a_2=\gamma_{CC}(n)+\gamma_{ss}(n)=\frac{2}{3}\,\gamma_{gg}(n)+\gamma_{ss}(n),~~\nonumber \\
&&a_1=\gamma_{NC}(n)\gamma_{CN}(n)+\gamma_{Cs}(n)\gamma_{sC}(n)+\gamma_{Ns}(n)\gamma_{sN}(n)-\gamma_{CC}(n)\gamma_{ss}(n)\nonumber \\
&&=\frac{1}{3}\,\gamma^2_{gg}(n)+\gamma_{gs}(n)\gamma_{sg}(n)-\frac{2}{3}\,\gamma_{gg}(n)\gamma_{ss}(n)
\,, ~\nonumber \\
&&a_0=\det(\hat{\gamma})=\gamma_{CN}(n)\gamma_{Ns}(n)\gamma_{sC}(n)-\gamma_{NC}(n)\gamma_{CN}(n)\gamma_{ss}(n)+\gamma_{NC}(n)\gamma_{sN}(n)\gamma_{Cs}(n)\nonumber \\
&&-\gamma_{CC}(n)\gamma_{Ns}(n)\gamma_{sN}(n)=-\frac{1}{3}\,\gamma^2_{gg}(n)\gamma_{ss}(n)+\frac{1}{3}\,\gamma_{gg}(n)\gamma_{gs}(n)\gamma_{sg}(n)
\,.
\label{ai_ac}
\eea

The solutions of Eq. (\ref{det_ac}) have a very complicated form. However, we are only interested in the area with low $x$ values, so knowing the exact
values for $\lambda_{j}$ $(j=+,0-)$  is not necessary for us. Indeed, we have an interest in the $\lambda_{j}$  values in the vicinity of the point $n=1$.
Moreover, we know from the conventional QCD case that quarks contribute only to $O(\omega)$ corrections to $\lambda_{j}$ for $n =1 + \omega$. Thus,
we can look for solutions of (\ref{det_ac}) in the following form
\be
\lambda_{+}=\gamma_{gg}\left(1+\delta_{+}\omega\right),~~\lambda_{0}=-\frac{1}{3}\gamma_{gg}\left(1+\delta_{0}\omega\right),~~
\lambda_{-}= \delta_{-}\omega\,\gamma_{gg},
 \label{ai_ac.1}
 \ee
with the unknown coefficients $\delta_{j}$ $(j=+,0,-)$.

Substituting the expressions for $\lambda_{+}$ and $\lambda_{0}$ into Eq. (\ref{det_ac}), we find the values $\delta_{+}$ and $\delta_{0}$:
 \be
 \delta_{+}= \frac{4n_f}{81},~~
 \delta_{0}=0\,.
\label{la+0}
 \ee

 Using the representation of  (\ref{det_ac}) as
 \be
 \det(\hat{\gamma}-\lambda I)=-(\lambda-\lambda_{+})(\lambda-\lambda_{0})(\lambda-\lambda_{-})\,,
\label{det_ac1}
\ee
we fix $\delta_{-}$ as
\be
\delta_{-}=-\frac{4n_f}{81}\,.
\label{la-}
 \ee

So, for $n=1+\omega$, we have
\be
\lambda_{+}=\gamma_{gg}\left(1+\frac{4n_f}{81}
  \omega\right),~~\lambda_{0}=-\frac{1}{3}\gamma_{gg},~~
\lambda_{-}=-\frac{4n_f}{81}
\omega\,\gamma_{gg},~~
 \label{la+0-}
 \ee
 i.e. $\lambda_{\pm}$ is the same as $\lambda_{\pm}$  in the case of ordinary QCD, a $\lambda_{0}$ is the same as in the case without quarks..

To construct the eigenvectors $\vec{\Psi}_{j}$ $(j=+,0,-)$ we use the following equation
\be
\bigl(\hat{\gamma}-\lambda_{j} I\bigr)\vec{\Psi}_{j}=\left(\begin{array}{ccc}
\gamma_{CC}(n)-\lambda_{j}&\gamma_{CN}(n)&\gamma_{Cs}(n)\\
\gamma_{NC}(n)&-\lambda_{j}&\gamma_{Ns}(n)\\
  \gamma_{sC}(n)&\gamma_{sN}(n)&\gamma_{ss}(n)-\lambda_{j}
\end{array}\right)\vec{\Psi}_{j}=0
 \label{Psi_pm_ac}
\ee
and after simple algebra obtain 
\be
\vec{\Psi}_{j}=\left(\begin{array}{c}
\Psi_{j}\\
b_{2,j}\Psi_{j}\\
b_{3,j}\Psi_{j}
\end{array}\right),~
 \label{b_pm_N}
\ee
with arbitrary values of $\Psi_{j}$
and
\be
b_{2,+}=\frac{1}{3},~~b_{3,+}(n)=\frac{4n_f}{27}
\omega,~~
b_{2,0}=-1,~~b_{3,0}=0,~~b_{2,-}=\frac{1}{3},~~b_{3,-}=-K_{-},
\label{b_j}
\ee
where
\be
K_{-}=\frac{4}{3}\, 
\frac{\lambda_{+}}{\gamma_{gs}} \approx 3\,.
\label{K-}
\ee
with $\lambda_{+}$ defined in (\ref{la+0-}).
Note that the exact value of $K_{-}$ sometimes is more convenient in calculations.

 The matrix $\hat{U}$ is constructed with help of the eigenvectors $\vec{\Psi}_{j}$ as
 \be
\hat{U}=\left(\begin{array}{ccc}
\Psi_{+}&\Psi_{0}&\Psi_{-}\\
b_{2,+}\Psi_{+}&b_{2,0}\Psi_{-}&b_{2,-}(n)\Psi_{-}\\
b_{3,+}\Psi_{+}&b_{3,0}\Psi_{-}&b_{3,-}(n)\Psi_{-}
\end{array}\right)\,.
 \label{U_ac}
\ee

The matrix $\hat{U}^{-1}$ is obtained in the standard way as
\be
\hat{U}^{-1}=\frac{adj(U)}{\det U},~~adj(U)=\left(\begin{array}{ccc}
A_{11}&A_{12}&A_{13}\\
A_{21}&A_{22}&A_{23}\\
A_{31}&A_{32}&A_{33}
\end{array}\right),~~A_{ij}=(-1)^{i+j}\,M_{ij}\,,
 \label{U-1_ac}
\ee
where $M_{ij}$ are the minors of the matrix $\hat{U}$.

In the present case,
\bea
&&\det \hat{U}=\frac{4}{3}K_{-}\left(1+\frac{4n_f}{81}
  \omega\right)\Psi_{+}\Psi_{0}\Psi_{-},~~\nonumber\\
&&M_{11}= K_{-}\Psi_{0}\Psi_{-},~~M_{12}=-\frac{1}{3}K_{-}\left(1+\frac{4n_f}{81}
  \omega\right)\Psi_{+}\Psi_{-},~~M_{13}=\frac{4n_f}{27}
\omega\Psi_{+}\Psi_{0},\nonumber\\
&&M_{21}=-K_{-}\Psi_{0}\Psi_{-},~~M_{22}=-K_{-}\left(1+\frac{4n_f}{81}
  \omega\right)\Psi_{+}\Psi_{-},~~M_{23}=-\frac{4n_f}{27}
\omega\Psi_{+}\Psi_{0},\nonumber\\
&&M_{31}= \frac{4}{3}\,\Psi_{0}\Psi_{-},~~M_{32}=0,~~M_{33}=-\frac{4}{3}\Psi_{+}\Psi_{0}
 \label{detU_ac}
 \eea
 and
 \be
 \hat{U}^{-1}=\frac{1}{\det \hat{U}}\left(\begin{array}{ccc}
K_{-}\Psi_{0}\Psi_{-}&K_{-}\Psi_{0}\Psi_{-}& \frac{4}{3}\,\Psi_{0}\Psi_{-}\\
   \frac{1}{3}K_{-}\left(1+\frac{4n_f}{81}
   \omega\right)\Psi_{+}\Psi_{-}&-K_{-}\left(1+\frac{4n_f}{81}
                                  \omega\right)\Psi_{+}\Psi_{-}&0\\
   \frac{4n_f}{27} \omega\Psi_{+}\Psi_{0}&
                                           \frac{4n_f}{27}\omega\Psi_{+}\Psi_{0}&-\frac{4}{3}\Psi_{+}\Psi_{0}
\end{array}\right)\,.
 \label{U-1.1_ac}
\ee

\section{Diagonalization of  DGLAP equations}
\def\theequation{C\arabic{equation}}
\setcounter{equation}{0}

After diagonalizing the corresponding AD matrices, we can proceed to diagonalize the DGLAP equations themselves. As in Appendix B, it is convenient
to start with the case of ordinary QCD.

\subsection{QCD}

Multiply by  the matrix $\hat{U}^{-1}$ on Eq. (\ref{DGLAPM}). Since elements of the matrix $\hat{U}^{-1}$ are $Q^2$-independent, we have
\be
\frac{d}{d\ts}\, \left[\hat{U}^{-1}\left(\begin{array}{c}
f_{g}(n)\\
f_s(n)
\end{array}\right)\right] ~=~ -\frac{1}{2\beta_0}\, \hat{U}^{-1}
\hat{\gamma}\,\hat{U}\hat{U}^{-1} \left(\begin{array}{c}
f_{g}(n)\\
f_s(n)
\end{array}\right)\,.
\label{DGLAPMat.1}
\ee

Introduce the new vector
\be
\vec{\tilde{f}}(n)=\left(\begin{array}{c}
f^+(n)\Psi^{-1}_{+}\\
f^-(n)\Psi^{-1}_{-}\
\end{array}\right)= \hat{U}^{-1}\left(\begin{array}{c}
f_{g}(n)\\
f_s(n)
\end{array}\right)\,,
\label{tvec}
\ee
where
\be
f^+(n)=\alpha(n)f_{g}(n)+\ep(n)f_{g}(n),~~f^-(n)=(1-\alpha(n))f_{g}(n)-\ep(n)f_{g}(n)=f_{g}(n)-f^+(n)
\label{tvec1}
\ee
and
\be
\alpha(n)=\frac{\gamma_{gg}(n)-\lambda_{-}(n)}{\lambda_{+}(n)-\lambda_{-}(n)},~~\ep(n)=\frac{\gamma_{gs}(n)}{\lambda_{+}(n)-\lambda_{-}(n)}
\label{al}
\ee

At $n=1+\omega$, we have
\be
\alpha(n)=1-\frac{4n_f}{81}
\omega,~~\ep(n)=\frac{4}{9}\left(1+\frac{\omega}{6}\left[1-\frac{7n_f}{27}\right]\right)\,.
 \label{al.1}
 \ee

From Eq.(\ref{DGLAPMat.1}) we have 
\be
\frac{d}{d\ts}\,\vec{\tilde{f}}(n)~=~ -\frac{1}{2\beta_0}\,\left(\begin{array}{cc}
\lambda_{+}(n)&0\\
0&\lambda_{-}(n)
\end{array}\right) \vec{\tilde{f}}(n)\,,
\label{DGLAPMat.2}
\ee
or in the form of the ``$\pm$''-components
\be
\frac{f^{\pm}(n)}{d\ts}=-d_{\pm}(n)\,f^{\pm}(n),~~ d_{\pm}(n)=\frac{\lambda_{\pm}(n)}{2\beta_0}\,.
\label{DGLAPpm}
\ee

The solution of (\ref{DGLAPpm}) is very simple:
\be
f^{\pm}(n,Q^2)=f^{\pm}(n,Q_0^2)\, e^{-d_{\pm}(n)\,\ts}\,,
\label{DGLAPpm1}
\ee
where $f^{\pm}(n,Q_0^2)$ are some initial conditions, which should be fixed from experimental data. 

To return to PDFs $f_{a}(x,Q^2)$ we should apply  the matrix $\hat{U}$ to the vector $\vec{\tilde{f}}(n)$. We have
\bea
&&\left(\begin{array}{c}
f_{g}(n)\\
f_s(n)
\end{array}\right)=\hat{U}\,\vec{\tilde{f}}(n)=\left(\begin{array}{cc}
\Psi{+}&\Psi{-}\\
b_{+}(n)\Psi{+}&b_{-}(n)\Psi{-}
\end{array}\right)\, \left(\begin{array}{c}
f^+(n)\Psi^{-1}_{+}\\
f^-(n)\Psi^{-1}_{-}
\end{array}\right)\nonumber \\
&&=\left(\begin{array}{c}
f^+(n)+f^-(n)\\
b_{+}(n)f^+(n)+b_{-}(n)f^-(n)
\end{array}\right)\,
\label{PDFs}
\eea
where $b_{\pm}(n)$ is defined above in (\ref{b_pm}). For $n=1+\omega$, their form can be found in (\ref{b_pm.1}).
We see that in the end, all dependence on $\Psi{\pm}$ disappears.

Now we would like to repeat the sequence of our actions. First, using the matrix $\hat{U}^{-1}$ applied to the vector $\vec{f}(n)$, we
proceed to the `$\pm$"components of $f^{\pm}(n)$, which evolve independently according to (\ref{DGLAPpm}). In a sense, the matrix $\hat{U}^{-1}$
defines basically the initial conditions of $f^{\pm}(n,Q_0^2)$ in (\ref{DGLAPpm1}). The second step is to convert $f^{\pm}(n)$ to $f_{a}(n)$, or,
equivalently, to represent PDF $f_{a}(n)$ as combinations of $f_a^{\pm}(n)$, which they are defined using $f^{\pm}(n)$.
This can be done using the matrix $\hat{U}$ (see Eq. (\ref{PDFs})) and express $f_g^{\pm}(n)=f^{\pm}(n)$ and $f_s^{\pm}(n)=b_{\pm}\,f^{\pm}(n)$.

\subsection{QCD with the Abelian decomposition but without quarks}

This case is very close to the QCD case, considered above. Only we should replace the ``$-$''-component by the ``$0$''-component.

Moreover, in the case,
\be
f^+(n)=\frac{3}{4}\bigl(f_{C}(n)+f_{N}(n)\bigr),~~f^0(n)=\frac{1}{4}\bigl(f_{C}(n)-3f_{N}(n)\bigr)=f_{C}(n)-f^+(n)\,,
\label{tvec1_ab}
\ee
which evolve independently of each other as
\be
f^{i}(n,Q^2)=f^{i}(n,Q_0^2)\, e^{-d_{i}(n)\,\ts}\,,~~(i=+,0),~~d_{+}(n)=d_{gg}(n),~~d_{0}(n)=-\frac{1}{3}\,d_{gg}(n)\,.~~
\label{DGLAPpm_ab}
\ee
So, the results (\ref{tvec1_ab}) are mostly related to the initial conditions in (\ref{DGLAPpm_ab}). 

The inverse relation has the form
\be
f_{C}(n)=f^+(n)+f^0(n),~~f_{N}(n)=b^+f^+(n)+b^0f^0(n)\,,
\label{tvec2_ab}
\ee
where $b^+$ and $b^0$ are defined above in Eq. (\ref{b_pm_ab}). In a sence, it defines the ``$i$''=components of $f_{C,N}(n)$ in the form
\be
f_{C,N}(n)=\sum_{+,0}\, f_{C,N}^{i}(n),~~f_{C}^{i}(n)=~f^{i}(n),~~f_{N}^{i}(n)=~b_{i}\,f^{i}(n)\,.
\label{tvec3_ab}
\ee

\subsection{QCD with the Abelian decomposition and with quarks}

Introducing the new vector
\be
\vec{\tilde{f}}(n)=\left(\begin{array}{c}
f^+(n)\Psi^{-1}_{+}\\
f^0(n)\Psi^{-1}_{0}\\
  f^-(n)\Psi^{-1}_{-}
\end{array}\right)= \hat{U}^{-1}\left(\begin{array}{c}
  f_{C}(n)\\
  f_{N}(n)\\
f_s(n)
\end{array}\right)\,,
\label{tvec_ac}
\ee
where
\bea
&&f^+(n)=\frac{3}{4}\bigl(f_{C}(n)+f_{N}(n)+C\,f_{s}(n)\bigr),~~f^0(n)=\frac{1}{4}\bigl(f_{C}(n)-3f_{N}(n)\bigr),~~\nonumber\\
&&f^-(n)=
\frac{1}{3}\bigl(\frac{n_f}{9}\omega\,[f_{C}(n)+f_{N}(n)]-f_s(n)\bigr),
\label{tvec1_ac}
\eea
which evolved independently of each others as
\be
f^{j}(n,Q^2)=f^{j}(n,Q_0^2)\, e^{-d_{j}(n)\,\ts}\,,(j=+,0,-),~~
\label{DGLAPpm_ac}
\ee
where $d_{\pm}(n)$ are defined in (\ref{DGLAPpm}) and $d_{0}(n)$ is defined in (\ref{DGLAPpm_ab}).

As in the previous subsections, the transformation of $f_c(n)$ $(c=C,N,s)$ to $f^{j}(n)$ are mainly applied for the initial conditions in (\ref{DGLAPpm_ac}).

The representation  $f_c(n)$  in terms of  $f^{j}(n)$ is performed by the matrix $\hat{U}$ in the form
\bea
&&f_{C}(n)=f^+(n)+f^0(n)+f^-(n),~~f_{N}(n)=\frac{1}{3}f^+(n)-f^0(n)+\frac{1}{3}f^+(n)\,,\nonumber \\
&&f_{s}(n)= 
\frac{4n_f}{27}\omega f^+(n)- 
3f^-(n)
\label{tvec2_ac}
\eea
This leads to the following representation
\be
f_{c}(n)=\sum_{+,0,-}\,f_{c}^{j}(n),~~(c=C,N,s)\,,
\label{tvec3_ac}
\ee
where
\be
f_{C}^{j}(n)=f^{j}(n),~~f_{N}^{j}(n)=b_{2,j}\,f^{j}(n),~~f_{s}^{j}(n)=b_{3,j}\,f^{j}(n)\,,
\label{tvec4_ac}
\ee
with
\be
b_{2,\pm}=\frac{1}{3},~~b_{2,0}=-1,~~b_{3,+}= 
\frac{4n_f}{27}\omega,~~b_{3,0}= 0,~~b_{3,-}= 3\,. 
\label{tvec5_ac}
\ee

\section{Small $x$ asymptotics of PDFs}
\def\theequation{D\arabic{equation}}
\setcounter{equation}{0}

Now we present the approch to finding the small $x$ asymptotics of PDFs based on the values of the Mellin moments.
We consider the cases of traditional QCD and QCD with the Abelian decomposition separately.
  
First, we look at the Mellin convolution (\ref{Mellin}) in the main text. Let $F_a(x)$ be some splitting function
having the Mellin moment $M_a(n)$:
\be
M_a(n)=\int_0^1\, x^{n-1}\, F_a(x)
\label{Man}
\ee
and $F_b(x)$ is a parton density with the low $x$ asymptotics:
\be
xF_b(x)=x^{-\alpha}\,\tilde{F}_b(x)\,,
\label{Fb[}
\ee
where $\tilde{F}_b(x)$ is a flat function at $x \to 0$.

Then, the  Mellin convolution (\ref{Mellin}) can be represented in the form
\be
F_a(x)\otimes F_b(x)\approx F_b(x)\, \int^1_x\,\frac{dy}{y}\,F_a(y)\,y^{\alpha+1}\,.
\label{Mellin1}
\ee

For $x\to 0$, the integral in r.h.s. can be considered (see \cite{Kotikov:1993xe}) as the Mellin moment of the splitting function $F_a(x)$ with $n=1+\alpha$: 
\footnote{Strictly speaking, this is correct if the Mellin moment $M_a(1+\alpha)$ does not have a pole $\sim 1/\alpha$, which becomes to be singular when
  $\alpha \to 0$. This case is much more complicated, and its consideration can be found in \cite{Q2evo,Kotikov:2007ua}. However, this case is not
  required in this case.} 
\be
F_a(x)\otimes F_b(x)\approx M_a(1+\alpha)\,  xF_b(x)\,. 
\label{Mellin2}
\ee

\subsection{QCD}

Now we reproduce the small $x$ asymptotics of the gluon density, shown in Eq. (\ref{G}) of the main text, as the simplest but most important result of our analysis.

We begin by considering its Mellin moment  $f_g(n,Q^2)$, which has the following result 
\be
f_g(n,Q^2)=f_g(n,Q_0^2)\,e^{-d_{gg}(n)\ts}\,,
\label{fgD}
\ee
where $f_g(n,Q_0^2)$ is the initial condition. This result can be obtained from the DGLAP equation (\ref{DGLAPMat}), when we omit the contribution of quarks.
Now we split $d_{gg}(n)$ into the singular and regular parts for $n \to 1$:
\be
d_{gg}(n)=\frac{\hat{d}_{gg}}{\omega} +\overline{d}_{gg}(n),~~\hat{d}_{gg}=-\frac{4C_A}{\beta_0}\,.
\label{dgg2parts}
\ee

Let us now consider Eq. (\ref{fgD}) with the regular part omitted, i.e. when $\overline{d}_{gg}(n)=0$. In addition, we take the flat initial condition
$f_g(n,Q_0^2)=A_g$, which leads to its moment in the form of $M_g(n,Q_0^2)=A_g/\omega$. So we have
\be
\tilde{f}_g(n,Q^2)=\frac{A_g}{\omega} \,e^{-\hat{d}_{gg}\ts/\omega}=A_g\,\sum_{k=0}^{\infty}\,\frac{{(|\hat{d}_{gg}|\ts)}^k}{k!\omega^{k+1}}\,,
\label{tfg}
\ee
since $\hat{d}_{gg}$ 
is negative (see (\ref{dgg2parts})).

Note that the Mellin moment of the function $ln^k(1/x)/x$ is
\be
\int_0^1\ \frac{dy}{y}\,y^{n-1} ln^k(1/x)=\frac{k!}{(n-1)^{k+1}}
  \label{MMk}
  \ee
and thus the inverse Mellin transform on both sides in Eq. (\ref{tfg}) has the form
\be
x\tilde{f}_g(x,Q^2)=A_g\,\sum_{k=0}^{\infty}\,\frac{{(|\hat{d}_{gg}|\ts\ln(1/x))}^k}{(k!)^2}=A_g\,I_0(\sigma)\,,
\label{tfgx}
\ee
where $I_0$ in modified Bessel function and $\sigma$ is defined in Eq. (\ref{G1}) of the main text.

Considering Eq. (\ref{fgD}) in the form
\be
f_g(n,Q^2)=\tilde{f}_g(n,Q^2)\,e^{-\overline{d}_{gg}(n)\ts}\,,
\label{fgDform}
\ee
we see that in the $x$-space it can be represented as the Mellin convolution of $x\tilde{f}_g(x,Q^2)$ and the inverse Mellin transform of
$\exp{(-\overline{d}_{gg}(n)\ts)}$.

Since $I_0(\sigma)$
increases at $x\to 0$ faster than any degree of $\ln(1/x)$, and
slower than any degree of $x$, approximated solution for $xf_g(x,Q^2)$ contains the product of $x\tilde{f}_g(x,Q^2)$ and the first moment
$\exp{(-\overline{d}_{gg}(n=1)\ts)}$ according to Eq. (\ref{Mellin2}). This is precisely  shown in Eq. (\ref{G}) of the main text.

The ``$+$''-component of the Mellin moment for the quark density contains the additional coefficient $\omega$ (see $b_{+}$ in Eq. (\ref{b_pm.1})).
  Therefore, here we should also consider the case of $\omega f_g(n,Q^2)$, i.e.
\be
\omega f_g(n,Q^2)=\omega f_g(n,Q_0^2)\,e^{-d_{gg}(n)\ts}=A_g \,e^{-d_{gg}(n)\ts},
\label{fgDom}
\ee

The real difference comes in the results for $\hat{f}_g(n,Q^2)=\omega \tilde{f}_g(n,Q^2)$ and in the inverse Mellin transform $x\hat{f}_g(x,Q^2)$.
By analogy with (\ref{tfg}), we have
\be
\hat{f}_g(n,Q^2)=A_g \,e^{-\hat{d}_{gg}\ts/\omega}=A_g\,\sum_{k=0}^{\infty}\,\frac{{(|\hat{d}_{gg}|\ts)}^k}{k!\omega^{k}}\,.
\label{hfg}
\ee

Now we have to consider the cases with $k=0$ and $k\geq 1$ separately. The inverse Mellin transform for the case $k=0$ results in $\delta(1-x)$, and
this contribution should be omitted for the low $x$ asymptotics. The inverse Mellin transformation in the case of $k\geq 1$ leads to
\be
x\hat{f}_g(x,Q^2)=A_g\,\sum_{k=1}^{\infty}\,\frac{{(|\hat{d}_{gg}|\ts\ln(1/x))}^k}{k!(k-1)!}=A_g\,\rho\,I_1(\sigma)\,,
\label{tfg1}
\ee
where $I_1$ in modified Bessel function and $\rho$ and $\sigma$ are defined in Eq. (\ref{G1}) of the main text.

So, the final result for $xf^{+}_s(x,Q^2)$ can be obtained similarly to $xf_g(x,Q^2)$.
This is precisely shown in Eq. (\ref{GSpm}) of the main text.
Note that, since $\rho\sim\ln^{-1/2}(1/x)$, the quark density $xf^{+}_s(x,Q^2)$ is suppressed at a low $x$ values compared with the gluon
density $xf^{+}_g(x,Q^2)$.

Now we get the formulas for gluon and quark densities shown in Eq. (\ref{GSpm}) of the main text. Keeping only the leading terms for $\omega \to 0$,
we get for $f_a(n,Q_0^2)=A_a$ the following expressions
\be
f^+(n,Q_0^2)=A_g+ 
\frac{4}{9}A_s,~~f^-(n,Q_0^2)=- 
\frac{4}{9}A_s
\label{fpmFi}
\ee
and, thus,
\bea
&&f_g^+(n,Q_0^2)=f^+(n,Q_0^2)=A_g+
\frac{4}{9}A_s,~~f_s^+(n,Q_0^2)=b_{+}\,f^+(n,Q_0^2)=\frac{n_f\omega}{9}
\left(A_g+ 
\frac{4}{9}A_s\right),~~\nonumber \\
&&f^-_g(n,Q_0^2)=f^-(n,Q_0^2)=- 
\frac{4}{9}A_s,~~
f^-_s(n,Q_0^2)=b_{-}\,f^-(n,Q_0^2)=A_s,~~
\label{fapmFi}
\eea

Using the $Q^2$-evolution of the ``$\pm$''-components given in (\ref{DGLAPpm1}) and performing the inverse Mellin transformation, as it shown above,
we  restore Eq. (\ref{GSpm}) of the main text.

\subsection{QCD with the Abelian decomposition but without quarks}

By analogy with the QCD case, we have
\be
f^+(n,Q_0^2)=\frac{3}{4}\,\bigl(A_C+A_N\bigr),~~f^0(n,Q_0^2)=\frac{1}{4}\,\bigl(A_C-3A_N\bigr)
\label{fpmFiN}
\ee
and, thus,
\bea
\aligntwo f_C^+(n,Q_0^2)=f^+(n,Q_0^2)=\frac{3}{4}\,\bigl(A_C+A_N\bigr),~~f_N^+(n,Q_0^2)=b_{+}\,f^+(n,Q_0^2)=\frac{1}{4}\,\bigl(A_C+A_N\bigr),~~~~~\nonumber \\
\aligntwo f^0_C(n,Q_0^2)=f^0(n,Q_0^2)=\frac{1}{4}\,\bigl(A_C-3A_N\bigr),~~f^0_N(n,Q_0^2)=b_{0}\,f^0(n,Q_0^2)=\frac{1}{4}\,\bigl(3A_N-A_C\bigr)\,.~~~~~
\label{fapmFiN}
\eea

Using the $Q^2$-evolution of the ``$i$''-components $(i=+,0)$ given in (\ref{DGLAPpm_ab}) and performing the inverse Mellin transformation, 
we restore Eq. (\ref{CNp0}) of the main text.

\subsection{QCD with the Abelian decomposition and  with quarks}

By analogy with the previous subsections, we have
\be
f^+(n,Q_0^2)=\frac{3}{4}\,\left(A_C+A_N+ 
 \frac{4}{9}A_s \right),~f^0(n,Q_0^2)=\frac{1}{4}\,\bigl(A_C-3A_N\bigr),~f^-(n,Q_0^2)=- 
\frac{1}{3}\,A_s
\label{fpmFiq}
\ee
and, thus,
\bea
&&f_C^+(n,Q_0^2)=f^+(n,Q_0^2)=\frac{3}{4}\,\left(A_C+A_N+ 
 \frac{4}{9}A_s \right),~~\nonumber \\
&&f_N^+(n,Q_0^2)=b_{2,+}\,f^+(n,Q_0^2)=\frac{1}{4}\,\left(A_C+A_N+ 
  \frac{4}{9}A_s \right),~~\nonumber \\
&&f_s^+(n,Q_0^2)=b_{3,+}\,f^+(n,Q_0^2)= 
\frac{n_f\omega}{9}\,\left(A_C+A_N+ \frac{4}{9}A_s \right),~~\nonumber \\
&&f^0_C(n,Q_0^2)=f^0(n,Q_0^2)=\frac{1}{4}\,\bigl(A_C-3A_N\bigr),~~\nonumber \\
&&f^0_N(n,Q_0^2)=b_{2,0}\,f^-(n,Q_0^2)=\frac{1}{4}\,\bigl(3A_N-A_C\bigr),~~
f^0_s(n,Q_0^2)=0,\nonumber \\
&&f^-_C(n,Q_0^2)=f^-(n,Q_0^2)=- 
\frac{1}{3}\,A_s,~~f^-_N(n,Q_0^2)=b_{2,-}\,f^-(n,Q_0^2)=- 
\frac{1}{9}\,A_s,~~\nonumber \\
&&f^-_s(n,Q_0^2)=b_{3,-}\,f^-(n,Q_0^2)=A_s,~~
\label{fapmFiq}
\eea

Using the $Q^2$-evolution of the ``$j$''-components $(i=+,0)$ given in (\ref{DGLAPpm_ac}) and performing the inverse Mellin transformation, 
we  restore Eq. (\ref{CNsp0m}) of the main text.


\end{document}